\documentclass{article}

\usepackage[preprint]{neurips_2026}
\usepackage[utf8]{inputenc}
\usepackage[T1]{fontenc}
\usepackage{amsmath,amssymb,amsfonts}
\usepackage{booktabs}
\usepackage{hyperref}
\usepackage{url}
\usepackage{microtype}
\hypersetup{hidelinks}

\title{Dynamic Valuation of Intangible Assets:\\
A Hierarchical Data-Driven Framework for Patent Portfolio Valuation}

\author{%
  Toshiaki Koike-Akino \qquad Vladislav Blaykhman \qquad Gene V. Vinokur \\
  Mitsubishi Electric Research Laboratories (MERL) \\
  201 Broadway, Cambridge, MA 02139 \\
  \texttt{\{koike, blyakhman, vinokur\}@merl.com}
}

\begin{document}
\maketitle

\begin{abstract}
Valuation of intangible assets is challenging when their contribution to enterprise value is indirect, heterogeneous, and changes over time. We propose a hierarchical, data-driven framework for learning the contribution of such assets from longitudinal, publicly available financial, operational, market, and intellectual-property data. Company value is represented as a weighted combination of observable parameters, including revenue, earnings, employment, R\&D expenditure, and detailed patent-portfolio descriptors, where the parameter-specific valuation weights are learned from historical data and allowed to vary with time. To address heterogeneity and limited company-specific observations, the model employs progressive zooming, in which broad valuation relationships are learned across a population of firms and progressively refined at the industry, sector, business or technology type, and individual-company levels. The resulting hierarchy allows local valuation relationships to depend on statistically stronger relationships learned from broader populations while identifying company-specific deviations. Once trained, the model can be interrogated counterfactually to estimate the model-implied contribution of indirectly valued assets. For patent portfolios, this enables estimation of the contribution of the overall portfolio, individual technology classes, and hypothetical portfolio changes to enterprise value. The framework thereby provides an interpretable approach for learning how intangible assets contribute to company valuation and how those contributions vary across firms and over time.
\end{abstract}

\section{Introduction}

The valuation of assets whose contribution to corporate performance is indirect remains a fundamental challenge in finance, innovation management, and intellectual-property strategy. While the economic effects of conventional variables such as revenue, earnings, sales, assets, and employment can often be observed relatively directly, other assets---including research capabilities, technological knowledge, and patent portfolios---may influence enterprise value indirectly and with substantial time delays \citep{lev1996,corrado2009,peters2017}. Previous empirical research has established relationships between patent-based indicators and market valuation, including evidence that citation-weighted patent stocks contain information beyond simple patent counts \citep{griliches1981,hall2005,kogan2017}. However, such relationships are heterogeneous across companies and industries and may change over time \citep{cockburn1988,chen2010}. This paper proposes a data-driven framework for learning these relationships from longitudinal, publicly available financial, operational, market, and intellectual-property data.

We represent the market value of a company as a dynamic, time-dependent function of a potentially large set of observable explanatory variables. These variables may include conventional financial and operational measures, such as revenue, earnings, sales, R\&D expenditure, assets, debt, and employment, together with indirect indicators such as numbers of patents, patent counts within individual technological classes, citations, patent age, remaining patent life, family size, geographic coverage, and other portfolio descriptors. Each variable is associated with a learned valuation weight that may itself vary with time, allowing the model to capture changes in the economic significance of particular assets and delayed relationships between changes in explanatory variables and subsequent changes in enterprise value. The learning problem therefore consists of identifying, from historical observations, the weights for time-dependent parameters and lag structures that best explain the observed evolution of company value.

To address heterogeneity and limited company-specific observations, the proposed approach employs a hierarchical, progressively localized learning architecture. Broad relationships are first learned from a large population of companies and are subsequently refined through progressively narrower models corresponding, for example, to an industry, sector, technological or business type, and ultimately an individual company. Parameters at each level are learned conditionally on the broader relationships established at preceding levels, allowing company-specific valuation behavior to be represented as a refinement of statistically stronger population-level relationships rather than learned independently from comparatively sparse company data. This progressive zooming strategy is conceptually related to multilevel and domain-decomposition approaches developed for physics-informed neural networks, in which global and localized representations cooperate to capture multiscale behavior \citep{moseley2023,dolean2024}. The resulting framework is nevertheless fundamentally data-driven and does not require a known governing financial equation; instead, the governing valuation relationships and their temporal dependencies are inferred from observed historical data.

The principal output of the learning process is therefore not merely a prediction of stock or enterprise value, but a learned dynamic valuation model describing how individual observable factors contribute to the historical evolution of value for a particular company within the context of its peers. Once learned, this model provides a mechanism for estimating the model-implied contribution of assets that cannot be valued directly from accounting information. For intellectual property, patent information can be represented at multiple levels of resolution, ranging from total portfolio size to individual technological classes, patent families, quality measures, or selected groups of patents. Counterfactual perturbations of these variables can then be propagated through the learned model. For example, the predicted value of a company under its observed patent portfolio can be compared with its predicted value when selected patent variables are removed, reduced, increased, or redistributed among technological classes.

This counterfactual capability provides a quantitative framework for estimating the model-implied value of an entire patent portfolio, particular technological portions of that portfolio, or prospective changes in patent strategy. It can identify patent classes whose historical contribution to enterprise value appears strongest, estimate the marginal value associated with increasing patent activity in particular technological areas, and evaluate how such effects vary with time, industry, and company characteristics. More generally, the proposed methodology provides a flexible framework for valuing any measurable asset or capability whose economic effect is indirect and temporally distributed. By combining longitudinal public data, dynamic parameter learning, hierarchical localization, and counterfactual analysis, the framework seeks to transform correlations between intangible assets and enterprise value into interpretable, company-specific models that can support valuation, investment analysis, and strategic asset management.

\section{Hierarchical time-varying valuation model}

We model the market value of a company as the observable output of a time-varying economic system whose behavior is determined by multiple measurable characteristics of the company and its operating environment. The central assumption is not that any individual parameter, such as revenue, research expenditure, or patent count, determines market value in isolation. Rather, enterprise value reflects the combined effect of many observable factors whose relative importance differs across industries, sectors, business models, and individual firms and may change over time. The objective of the proposed framework is therefore to learn these relationships directly from longitudinal data rather than imposing predetermined valuation coefficients.

For company \(i\), let \(V_{i}(t)\) denote its observed market value at time \(t\), and let \(X_{i,k}(t)\), \(k = 1,\ldots,K\), denote a set of observable explanatory variables. The basic valuation model is written as

\[\boxed{{\widehat{V}}_{i}(t) = w_{0,i}(t) + \sum_{k = 1}^{K}w_{i,k}(t)X_{i,k}(t)}\]

where \(w_{0,i}(t)\) is a time-dependent intercept and \(w_{i,k}(t)\) is the learned weight associated with parameter \(X_{i,k}(t)\). The weights are not assumed to be constant across companies or over time. Instead, they constitute the quantities learned by the model from historical observations. The formulation therefore preserves a transparent weighted representation of enterprise value while allowing a nonlinear learning architecture to determine how the individual weights evolve.

The explanatory vector \(X_{i}(t)\) can include any measurable parameter for which sufficiently consistent historical data are available. A principal advantage of the proposed methodology is that it does not require a specialized proprietary dataset. Many candidate variables can be obtained from publicly reported financial statements, regulatory filings, market databases, patent databases, and other public sources. Representative variables include revenue, sales, gross profit, operating income, net income, EBITDA, cash flow, total assets, cash holdings, debt, capital expenditure, number of employees, research and development expenditure, revenue growth, profit margins, and other measures of operating scale and financial performance. Macroeconomic or market variables may also be included where appropriate.

The framework additionally permits variables whose relationships to enterprise value are substantially less direct. Intellectual property is a primary example. Patent-related variables may include the total number of active patents, numbers of patents belonging to particular technology classes, numbers of patent families, forward citations, citation rates, international family size, geographic coverage, remaining patent life, portfolio age, filing rates, patent-class diversity, and combinations of such measurements \citep{trajtenberg1990,harhoff2003,gambardella2008}. A patent portfolio can therefore be represented at multiple levels of granularity. One component of \(X_{i}(t)\) may represent the total active portfolio, whereas other components may separately represent patents associated with semiconductor manufacturing, artificial intelligence, control technology, communications, power electronics, or any other technology categories appropriate for the companies under study.

A representative expanded model can consequently be expressed as

\[\begin{aligned}
\widehat{V}_{i}(t) ={}& w_{0,i}(t) + w_{rev,i}(t)R_i(t) + w_{sales,i}(t)S_i(t) \\
 &+ w_{income,i}(t)NI_i(t) + w_{EBITDA,i}(t)E_i(t) \\
 &+ w_{assets,i}(t)A_i(t) + w_{cash,i}(t)C_i(t) + w_{debt,i}(t)D_i(t) \\
 &+ w_{emp,i}(t)N_i(t) + w_{RD,i}(t)RD_i(t) + w_{capex,i}(t)CX_i(t) \\
 &+ \sum_{c=1}^{C} w_{i,c}^{P}(t)P_{i,c}(t)
  + \sum_{c=1}^{C} w_{i,c}^{Q}(t)Q_{i,c}(t) + \epsilon_i(t),
\end{aligned}\]

where \(P_{i,c}(t)\) represents the amount of patent activity associated with technology class \(c\), \(Q_{i,c}(t)\) represents one or more measures of the quality or characteristics of that patent group, and \(\epsilon_{i}(t)\) captures unexplained variation. In practice, variables having substantially different scales may be normalized, standardized, or logarithmically transformed before training. Thus, the equation should be understood as an interpretable representation of the model architecture rather than a requirement that raw dollar values and counts be combined directly.

\subsection{Time-dependent weights}

A distinguishing feature of the model is that the coefficients themselves are functions of time,

\[w_{i,k} = w_{i,k}(t).\]

This permits the economic significance of an explanatory variable to evolve. The relationship between revenues and market valuation may change as a company matures; the importance attributed to R\&D may increase when an industry enters a period of rapid technological change; and the valuation relevance of patents in a particular technological area may rise or decline as that technology emerges, matures, or becomes obsolete. A constant-coefficient model would average these potentially different regimes into a single parameter and could therefore conceal precisely the relationships that are of interest.

Importantly, making the weights functions of time also provides a first mechanism for capturing delayed economic effects without requiring a predetermined lag structure. For example, an increase in R\&D expenditure or patent activity may initially receive relatively little valuation weight, while the learned weight associated with that activity may increase at later times as technologies are commercialized \citep{chan2001,halloriani2006}. Explicit lagged variables can subsequently be incorporated where empirical testing demonstrates that doing so improves explanatory or predictive performance. The initial framework, however, deliberately avoids prescribing a specific delay and instead allows temporal variation to be learned from the data.

The time dependence of the coefficients must be constrained to prevent the model from simply fitting short-term market noise. In particular, neighboring values of a coefficient can be regularized so that

\[w_{i,k}(t + \Delta t) \approx w_{i,k}(t)\]

unless the observations provide sufficient evidence for a structural change. A corresponding temporal regularization term may take the form

\[\mathcal{L}_{time} = \lambda_t \sum_{i,k,t} \bigl[w_{i,k}(t+\Delta t)-w_{i,k}(t)\bigr]^2.\]

This imposes a preference for smoothly evolving economic relationships while retaining the ability to represent substantial changes when supported by the data.

\subsection{Hierarchical learning and progressive zooming}

Learning a completely independent set of time-varying parameters for each company would be undesirable. An individual company may provide only a few decades of annual or quarterly observations, whereas thousands of observations may be available collectively from related companies. Moreover, companies operating in similar economic and technological environments share many valuation relationships. The proposed framework therefore uses a hierarchical learning architecture in which broad relationships are learned using large populations and progressively refined as the analysis moves toward the individual company.

For each explanatory variable \(k\), the effective weight for company \(i\) is decomposed as

\[\boxed{\begin{aligned}
w_{i,k}(t) ={}& w_k^G(t) + \Delta w_k^{I(i)}(t) + \Delta w_k^{S(i)}(t) \\
 &+ \Delta w_k^{T(i)}(t) + \Delta w_k^{C_i}(t)
\end{aligned}}\]

where \(w_{k}^{G}(t)\) represents a global relationship, \(\Delta w_{k}^{I(i)}(t)\) represents an industry-specific correction, \(\Delta w_{k}^{S(i)}(t)\) represents a sector-specific correction, \(\Delta w_{k}^{T(i)}(t)\) represents a correction associated with a narrower business or technological type, and \(\Delta w_{k}^{C_{i}}(t)\) represents the residual company-specific correction.

This organization implements what we refer to as progressive zooming. At the broadest level, the global model learns relationships for which evidence is available across a large population of companies. The model then zooms into an industry and learns only the systematic differences between that industry and the global population. It subsequently zooms further into a sector and learns deviations from the industry behavior, followed by a narrower technological or business classification and ultimately the individual company. Each successive level therefore inherits information from the broader level instead of attempting to reconstruct the entire valuation relationship from its smaller dataset.

For example, consider the coefficient associated with R\&D expenditure. The effective coefficient for a particular company can be written as

\[\begin{aligned}
w_{RD,i}(t) ={}& w_{RD}^G(t) + \Delta w_{RD}^{I(i)}(t) \\
 &+ \Delta w_{RD}^{S(i)}(t) + \Delta w_{RD}^{T(i)}(t) + \Delta w_{RD}^{C_i}(t).
\end{aligned}\]

The global component may establish a broad positive relationship between R\&D and valuation. A technology-industry correction may indicate that this relationship is stronger among technology companies. A semiconductor-sector correction may further strengthen or alter that relationship, while the company-specific term describes whether the particular company historically receives a greater or smaller valuation response to R\&D than otherwise comparable firms.

The same decomposition is applied separately to every explanatory variable. Consequently, the revenue coefficient has its own global, industry, sector, type, and company components; the employee coefficient has a different set; and each patent class has its own hierarchy of weights. The model therefore does not assume that localization affects all variables identically. A particular sector may behave similarly to the broader industry with respect to revenues while differing substantially with respect to R\&D or patents.

\subsection{Interdependence of hierarchical parameters}

The different levels of the model are intentionally interdependent. The company-level parameters are not learned in isolation from the sector-level parameters, and the sector-level parameters are not learned independently of the industry model. Instead, each local component represents a correction to the broader model. This dependency allows statistical information to propagate from data-rich levels of the hierarchy toward data-poor levels.

This structure also provides an important mechanism for controlling overfitting. Local corrections can be penalized according to their magnitude:

\[\begin{aligned}
\mathcal{L}_{hier} ={}& \lambda_I \lVert \Delta \mathbf{w}^{I}\rVert_2^2
 + \lambda_S \lVert \Delta \mathbf{w}^{S}\rVert_2^2 \\
 &+ \lambda_T \lVert \Delta \mathbf{w}^{T}\rVert_2^2
 + \lambda_C \lVert \Delta \mathbf{w}^{C}\rVert_2^2.
\end{aligned}\]

The resulting learning process favors the broader model unless a local dataset provides sufficient evidence that a particular relationship is different. Thus, if a company's history is consistent with the sector relationship for employee count, the company-specific employee correction can remain close to zero. In contrast, if the company demonstrates a persistent valuation relationship with a particular patent category that is not observed elsewhere in the sector, the company-level patent coefficient can depart from the broader coefficient.

This mechanism makes the model simultaneously global and company specific. The global hierarchy provides robustness and statistical support, while progressively local models provide specificity. The final valuation function for an individual company therefore incorporates information derived from both comparable companies and the company's own historical behavior.

\subsection{Learning the valuation model}

The model parameters are learned by minimizing the discrepancy between observed and modeled historical valuations. A basic data-fitting objective is

\[\mathcal{L}_{value} = \sum_i \sum_t \bigl[V_i(t)-\widehat{V}_i(t)\bigr]^2.\]

The complete training objective can combine valuation error, hierarchical regularization, and temporal regularization:

\[\boxed{\mathcal{L} = \mathcal{L}_{value} + \mathcal{L}_{hier} + \mathcal{L}_{time} + \mathcal{L}_{reg}}\]

where \(\mathcal{L}_{reg}\) may include additional sparsity or complexity penalties. Sparsity is particularly attractive in this application because a large number of public variables and patent descriptors can initially be supplied to the model while allowing the learning process to suppress parameters that provide little additional explanatory information.

The resulting system therefore learns several forms of information simultaneously. It learns which variables matter, through the magnitudes of their weights; for which populations they matter, through differences among global, industry, sector, type, and company-specific components; and when they matter, through the evolution of those coefficients over time. A technology-class patent coefficient, for example, may be negligible globally, positive within one industry, stronger within a particular sector, unusually large for a particular company, and increasing over a particular historical period. Such a relationship would be difficult to reveal with either a conventional global regression or an independently trained company model.

\subsection{Interpretation of patent-related parameters}

Within this architecture, patent information is treated in the same formal manner as other observable company characteristics, but with substantially greater freedom in how it is represented. If \(P_{i,c}(t)\) denotes the number of active patents of company \(i\) belonging to technology category \(c\), then

\[w_{i,c}^{P}(t)P_{i,c}(t)\]

represents the model-implied contribution associated with that patent variable at time \(t\), conditional on all of the other included information. Patent quantity can additionally be complemented by quality indicators. For example,

\[Q_{i,c}(t) = \sum_{p \in \mathcal{P}_{i,c}(t)}^{}q_{p}(t),\]

where \(q_{p}(t)\) may depend on forward citations, family size, geographic coverage, remaining patent life, claim information, or other observable characteristics. The parameters used to construct such a quality measure can themselves be learned, thereby allowing the data to determine which properties of patents are relevant to enterprise valuation.

This representation is deliberately flexible. A first implementation may use a modest number of broad patent categories, while subsequent analyses may progressively subdivide categories that appear economically important. Thus, progressive zooming can occur not only across populations of companies but also across the patent portfolio itself: from total patent stock, to technology area, to CPC class or subclass, to patent families, and potentially to narrower groups of related patents.

After the model has been fitted and validated, its learned relationships can be interrogated through controlled modifications of the explanatory variables. For example, setting all patent-related variables to zero while holding the remaining company characteristics fixed produces a counterfactual valuation implied by the trained model. Removing only one technology category estimates the model-implied contribution associated with that portion of the portfolio, while increasing the representation of a particular patent class allows the model to evaluate a hypothetical portfolio expansion. These calculations should be interpreted as model-implied valuation contributions rather than automatically as causal asset values, but they provide a systematic means of analyzing assets whose contribution to financial performance is otherwise difficult to observe directly.

Overall, the proposed architecture can be viewed as a hierarchical, time-varying, interpretable valuation model. Its defining characteristics are the use of broad publicly available longitudinal data, explicit parameter-specific valuation weights, temporal evolution of those weights, progressive refinement from populations to individual companies, and statistical dependence among successive levels of the hierarchy. This structure permits the model to exploit the statistical strength of large datasets while preserving the company-specific relationships necessary for valuing indirect and heterogeneous assets such as intellectual property.

\section{Valuation of patent assets using the learned model}

Once the hierarchical time-varying valuation model has been trained and validated, it can be used not only to explain the historical evolution of company value but also to estimate the model-implied economic contribution of individual explanatory variables or groups of variables. This capability is particularly useful for assets whose contribution to enterprise value cannot be observed directly from accounting information. Intellectual property represents an important example. Although patents generally do not appear on a company's balance sheet at a value corresponding to their potential economic contribution, the learned model provides a mechanism for estimating how patent-related characteristics are associated with the market valuation of the company after accounting for conventional financial and operational factors. This extends the purpose of the model from prediction to valuation and interpretation.

Let the trained valuation model for company \(i\) be represented generally as

\[{\widehat{V}}_{i}(t) = F_{i}\left( \mathbf{X}_{i}^{F}(t),\mathbf{P}_{i}(t);\mathbf{W}_{i}(t) \right),\]

where \(\mathbf{X}_{i}^{F}(t)\) contains the company's non-patent financial and operational parameters, \(\mathbf{P}_{i}(t)\) contains the patent-related parameters, and \(\mathbf{W}_{i}(t)\) represents the time-dependent hierarchical weights learned from the global, industry, sector, business-type, and company-specific levels. The patent vector may contain total patent counts as well as more detailed descriptors such as patent counts by technology class, patent quality, citations, remaining patent life, family size, geographic coverage, and other portfolio characteristics. Importantly, once the model has been learned, the weights are held fixed during a valuation experiment. Patent valuation is then performed by modifying selected patent inputs and determining the corresponding change in the value predicted by the learned model.

\subsection{Counterfactual valuation of the patent portfolio}

The model-implied contribution of the entire patent portfolio can be estimated by comparing two evaluations of the same trained model. The first evaluation uses the company's observed financial, operational, and patent variables:

\[{\widehat{V}}_{i}^{observed}(t) = F_{i}\left( \mathbf{X}_{i}^{F}(t),\mathbf{P}_{i}(t);\mathbf{W}_{i}(t) \right).\]

A counterfactual evaluation is then performed in which the patent-related variables are removed while the remaining company parameters and the learned model weights are unchanged:

\[{\widehat{V}}_{i}^{no\text{-}IP}(t) = F_{i}\left( \mathbf{X}_{i}^{F}(t),\mathbf{0};\mathbf{W}_{i}(t) \right).\]

The difference between these predictions defines the model-implied contribution of the patent portfolio:

\[\boxed{IPV_{i}(t) = {\widehat{V}}_{i}^{observed}(t) - {\widehat{V}}_{i}^{no\text{-}IP}(t)}\]

This quantity represents the portion of predicted company value associated by the learned model with the patent-related characteristics of the company. Because the weights are learned using the hierarchical architecture, this estimate reflects not only the historical relationship observed for the individual company but also the relationships learned from its broader business type, sector, industry, and population of firms.

\subsection{Valuation of technological portions of a patent portfolio}

A principal advantage of representing patents through detailed portfolio descriptors is that the same procedure can be applied to selected portions of the portfolio. Let

\[\mathbf{P}_{i}(t) = \left\lbrack \mathbf{P}_{i,1}(t),\mathbf{P}_{i,2}(t),\ldots,\mathbf{P}_{i,C}(t) \right\rbrack\]

represent a partition of the company's patents among \(C\) technological categories. These categories may correspond to CPC or IPC classifications, internally defined technological areas, patent families, or technology clusters derived from patent information. The model-implied contribution of technology category \(c\) can be estimated by comparing the normal prediction with a counterfactual in which only the variables corresponding to category \(c\) are removed:

\[\boxed{\begin{aligned}
IPV_{i,c}(t) ={}& F_i\bigl(\mathbf{X}_i^F(t),\mathbf{P}_i(t);\mathbf{W}_i(t)\bigr) \\
 &- F_i\bigl(\mathbf{X}_i^F(t),\mathbf{P}_i(t)\mid
       \mathbf{P}_{i,c}(t)=0;\mathbf{W}_i(t)\bigr).
\end{aligned}}\]

The resulting values permit different portions of the portfolio to be compared within the same company. For example, the model may indicate that patents associated with one technological area have historically had a stronger relationship with company valuation than patents associated with another area. Because each patent category can have its own time-varying weight, the relative importance of different technological areas may also change over time.

\subsection{Marginal value of additional patent assets}

The learned model can also be used to estimate the marginal contribution associated with changes in a patent portfolio. Rather than removing an existing patent category, the corresponding input can be increased by an amount \(\Delta P_{c}\). The resulting change in predicted company value is

\[\boxed{\begin{aligned}
MV_{i,c}(t,\Delta P_c) ={}& F_i\bigl(\mathbf{X}_i^F(t),
  \mathbf{P}_i(t)+\Delta\mathbf{P}_{i,c};\mathbf{W}_i(t)\bigr) \\
 &- F_i\bigl(\mathbf{X}_i^F(t),\mathbf{P}_i(t);\mathbf{W}_i(t)\bigr).
\end{aligned}}\]

For sufficiently small changes, the marginal contribution can alternatively be characterized by the sensitivity

\[\boxed{m_{i,c}(t) = \frac{\partial{\widehat{V}}_{i}(t)}{\partial P_{i,c}(t)}.}\]

In the simplest weighted formulation, this sensitivity is closely related to the learned patent weight \(w_{i,c}^{P}(t)\). In a nonlinear implementation, however, the marginal contribution may depend on the existing state of the company and its portfolio. The value associated with an additional unit of patent activity can therefore differ between companies even within the same industry and can change as a company's existing patent position changes.

\subsection{Patent quality and remaining economic life}

Patent valuation need not be based solely on the number of patents. If the learned model includes patent-quality descriptors, the counterfactual analysis can distinguish changes in portfolio quantity from changes in portfolio characteristics. For example, a technology category can be represented by both its patent stock \(P_{i,c}(t)\) and a quality-adjusted measure \(Q_{i,c}(t)\). Counterfactual modifications can then separately examine the effects associated with patent quantity, citation influence, family size, geographic coverage, remaining patent life, or other characteristics represented in the trained model.

This distinction is particularly important because two companies possessing the same number of patents may possess portfolios with substantially different model-implied contributions to enterprise value. Similarly, ten patents near expiration need not be treated equivalently to ten recently granted patents having substantial remaining life. As patents expire, accumulate citations, enter additional jurisdictions, or otherwise change their observable characteristics, the patent vector \(\mathbf{P}_{i}(t)\) changes. The estimated contribution of the portfolio can therefore evolve even in the absence of new patent filings.

\subsection{Time-dependent patent valuation}

Because the valuation weights are functions of time, patent value is also inherently time dependent. For a particular patent category \(c\),

\[IPV_{i,c} = IPV_{i,c}(t).\]

A patent category that contributes strongly to predicted company value during one technological period may contribute substantially less during another. This feature permits the framework to capture the emergence, maturation, and decline of technologies. It also enables historical analysis of how financial markets have associated particular forms of technological capability with enterprise value.

The time dependence is especially relevant to strategic decision making. A patent portfolio should not necessarily be characterized by a single fixed valuation. Instead, the model produces a valuation trajectory,

\[\boxed{IPV_{i}\left( t_{1} \right),IPV_{i}\left( t_{2} \right),\ldots,IPV_{i}\left( t_{T} \right),}\]

which describes how the model-implied contribution of the portfolio has evolved over the observation period. Similar trajectories can be constructed for individual technology classes. These trajectories may reveal, for example, that the modeled contribution of a technological area is increasing even when its absolute number of patents remains approximately constant, suggesting that the market relationship associated with that technology is strengthening.

\subsection{Prospective patent portfolio analysis}

Counterfactual analysis can additionally be used prospectively to evaluate alternative portfolio configurations. Suppose that a company is considering increasing patent activity in several technological areas. Candidate portfolio modifications

\[\Delta\mathbf{P}^{(1)},\Delta\mathbf{P}^{(2)},\ldots,\Delta\mathbf{P}^{(J)}\]

can be separately introduced into the trained model. For each candidate strategy \(j\), the model-implied change in company value is

\[\boxed{\begin{aligned}
\Delta\widehat{V}_i^{(j)}(t) ={}& F_i\bigl(\mathbf{X}_i^F(t),
  \mathbf{P}_i(t)+\Delta\mathbf{P}^{(j)};\mathbf{W}_i(t)\bigr) \\
 &- F_i\bigl(\mathbf{X}_i^F(t),\mathbf{P}_i(t);\mathbf{W}_i(t)\bigr).
\end{aligned}}\]

Comparison of these quantities provides a means of ranking alternative patent portfolio strategies according to their predicted association with enterprise value \citep{grimaldi2015}. The analysis can therefore address questions that conventional patent-count statistics cannot: which technological areas appear most important to a particular company's valuation, whether strengthening an existing patent position is more strongly associated with value than entering a new technological area, and how these relationships differ from those of the company's sector or industry.

The hierarchical architecture provides additional information for such analysis. For example, the patent weight for technology \(c\) can be decomposed as

\[\begin{aligned}
w_{i,c}^{P}(t) ={}& w_c^{P,G}(t) + \Delta w_c^{P,I}(t) + \Delta w_c^{P,S}(t) \\
 &+ \Delta w_c^{P,T}(t) + \Delta w_c^{P,C_i}(t).
\end{aligned}\]

This decomposition makes it possible to determine whether the apparent importance of a technology is a general market phenomenon, an industry effect, a sector-specific characteristic, or an unusual feature of the individual company. Patent valuation is therefore not reduced to a single numerical estimate; the framework also provides an explanation of where the estimated contribution originates within the hierarchy.

\subsection{Interpretation and limitations of model-implied patent value}

The counterfactual quantities described above should initially be interpreted as model-implied valuation contributions, rather than direct estimates of causal patent value. The learned model identifies relationships in historical data after accounting for the other variables included in the model, but patents, R\&D expenditure, product development, revenue growth, and market expectations are economically interdependent. Removing a patent variable while holding all other company characteristics constant therefore represents a controlled model experiment rather than an assertion that the same company could have historically existed with identical products, revenues, R\&D, and competitive position but without its patents.

This distinction is important when the model is used for strategic decisions. A positive value of \(IPV_{i,c}(t)\) indicates that the learned model associates the corresponding patent characteristics with higher enterprise value, conditional on the other modeled variables. It does not by itself establish that acquiring or filing additional patents in that category will cause an equivalent increase in market capitalization. Prospective estimates should therefore be interpreted together with model uncertainty, out-of-sample validation, and, where possible, complementary causal or event-based analyses.

Nevertheless, the ability to conduct controlled counterfactual experiments provides a systematic mechanism for evaluating assets whose economic contribution is otherwise difficult to isolate. After learning the valuation relationship from publicly available longitudinal data, the same model can be used to estimate the contribution of the complete patent portfolio, compare technological portions of the portfolio, identify changes in their importance over time, and evaluate hypothetical portfolio modifications. In this manner, the learned valuation model transforms detailed patent information from a descriptive measure of technological activity into an interpretable input for intellectual-property valuation and strategic portfolio analysis.

\section{Future work}

The framework developed in this work provides an initial formulation for learning the relationship between publicly observable company characteristics, intellectual-property assets, and enterprise value. The present model intentionally retains an interpretable structure in which company value is represented through time-dependent weights associated with observable financial, operational, and patent-related parameters. Several extensions of this formulation provide promising directions for future research, particularly with respect to alternative model structures, latent representations, temporal dynamics, and the use of the learned model for investment analysis.

One important direction is the investigation of \textbf{alternative model architectures} for representing the relationship between company characteristics and enterprise value. The weighted formulation considered here provides direct interpretability because the learned coefficients can be associated with individual explanatory variables. However, the underlying relationships may be nonlinear, state dependent, or characterized by interactions among variables. Future work will compare the proposed formulation with nonlinear neural models, state-space models, recurrent architectures, neural differential-equation models, and other data-driven dynamical models. Such comparisons can determine the extent to which additional model complexity improves predictive performance while evaluating the corresponding loss of parameter-level interpretability.

A particularly interesting extension is to learn the valuation dynamics in a \textbf{latent space} rather than requiring the observable financial and intellectual-property variables themselves to provide a complete representation of company state. Revenue, employment, R\&D expenditure, patent activity, profitability, and other observable quantities may be manifestations of underlying characteristics---such as technological capability, innovation capacity, competitive position, or commercialization potential---that cannot be measured directly. A latent-state model could learn a lower-dimensional representation from the observable company variables and subsequently learn the evolution and valuation significance of this representation over time. The hierarchical progressive-zooming principle could then be applied within the latent space, allowing global, industry, sector, business-type, and company-specific models to share information while representing different underlying dynamics.

Future work will also investigate the temporal structure of the valuation relationship in greater detail. In the present formulation, explanatory variables and their learned weights are functions of time, permitting their economic significance to evolve. However, some variables may influence company value only after characteristic delays. R\&D investment may precede patent creation, patents may precede product commercialization, and commercialization may precede measurable revenue or market-value effects. Explicit distributed-lag models, learned delay structures, temporal kernels, or dynamical state-transition models could therefore be incorporated to determine not only \textbf{whether} a variable contributes to valuation, but also \textbf{when its contribution emerges and how long it persists}. This extension may be particularly important for intellectual property, for which economic effects may occur over substantially longer timescales than conventional financial indicators.

Another direction concerns the hierarchy used for progressive zooming. The present framework assumes a sequence such as global population, industry, sector, business or technology type, and individual company. Future studies can investigate whether these levels should be specified using established classifications or learned directly from data. Companies could, for example, be grouped according to similarities in financial dynamics, technological portfolios, patent classifications, or learned representations rather than conventional industry labels. The number and depth of hierarchical levels could likewise be adaptive. This would permit the model to discover populations of firms that share common valuation dynamics even when those populations do not correspond exactly to conventional industry boundaries.

The learned model also creates an opportunity to investigate \textbf{model-implied overvaluation and undervaluation}. This application requires particular care because a model trained to reproduce the observed valuation of a company cannot use the same observation to independently establish that the valuation is incorrect. Future work will therefore investigate out-of-sample and hierarchical benchmarking approaches in which valuation relationships are learned from broader populations or from information available only before the evaluation date. For example, a target company' s expected value could be estimated using global, industry, sector, and business-type models while withholding its company-specific correction. Alternatively, the model could be trained using observations available through time \(t\) and used to estimate company value at a subsequent time \(t+\Delta t\). The difference between the resulting model-implied value and observed market value could then be studied as a potential valuation-deviation signal.

Importantly, whether such deviations represent genuine investment opportunities is an empirical question rather than an assumption of the framework. Future work can therefore test whether companies identified as undervalued relative to the learned model subsequently exhibit positive abnormal returns and whether companies identified as overvalued subsequently underperform. Historical backtesting, leave-one-company-out experiments, rolling-window estimation, and comparisons against established financial factor models can be used to determine whether the valuation deviations contain information beyond conventional financial indicators. Patent variables can then be selectively included and excluded to test the more specific hypothesis that detailed intellectual-property information provides incremental predictive information concerning future company valuation.

Finally, future work can extend the counterfactual patent-valuation methodology from descriptive portfolio analysis toward \textbf{prescriptive intellectual-property management}. Once sufficiently validated, the model can be used to investigate hypothetical changes in patent quantity, quality, technological composition, geographic coverage, or remaining portfolio life. Optimization methods could then search for portfolio modifications predicted to produce the greatest model-implied contribution to enterprise value subject to constraints on R\&D expenditure, patenting cost, technological capability, and strategic objectives. Such extensions would transform the framework from a method for explaining the historical economic contribution of intellectual property into a potential decision-support system for coordinating technology development, patent portfolio management, corporate valuation, and investment analysis.

\section{Conclusion}

This work introduces a hierarchical, time-varying, data-driven framework for estimating the contribution of observable financial, operational, technological, and intellectual-property characteristics to enterprise value. The proposed approach learns parameter-specific valuation weights from longitudinal public data while progressively refining broad market relationships through industry, sector, business-type, and company-specific models. This progressive-zooming structure combines the statistical strength of large populations with the specificity required to characterize individual companies, while allowing valuation relationships to evolve over time.

The learned model provides a mechanism for evaluating assets whose economic contribution is indirect and difficult to observe through conventional accounting measures. In particular, counterfactual modification of patent-related parameters enables estimation of the model-implied contribution of an entire patent portfolio, individual technology classes, and prospective changes in portfolio composition. More broadly, the framework establishes a foundation for connecting intangible assets to enterprise value in an interpretable and empirically testable manner. Future extensions involving alternative dynamical models, latent representations, explicit temporal delays, and out-of-sample valuation analysis may further enable the framework to support intellectual-property strategy, corporate valuation, and investment decision making.

\bibliographystyle{plainnat}
\bibliography{references}

\end{document}